\documentclass[showkeys,showpacs,onecolumn]{revtex4-2}
\usepackage{graphicx}
\usepackage{dcolumn}
\usepackage{bm}
\usepackage{tikz}
\usepackage{amsmath,amssymb,amsfonts}
\usepackage{microtype}
\usepackage{hyperref}
\usepackage{bm}
\usepackage{tikz}
\usepackage{pgfplots}
\usepgfplotslibrary{groupplots} 
\pgfplotsset{compat=1.18}
\usepackage{booktabs} 
\usetikzlibrary{calc,3d,angles,quotes,positioning}
\usetikzlibrary{arrows.meta} 

\usepackage{helvet}

\usetikzlibrary{arrows.meta, positioning, shapes.geometric, calc}

\definecolor{navy}{RGB}{20, 54, 93}
\definecolor{teal}{RGB}{0, 128, 128}
\definecolor{amber}{RGB}{217, 119, 6}
\definecolor{crimson}{RGB}{185, 28, 28}
\definecolor{slate}{RGB}{71, 85, 105}
\definecolor{panelbg}{RGB}{248, 250, 252}
\definecolor{bordergray}{RGB}{203, 213, 225}

\usepackage[tight,TABTOPCAP]{subfigure}
\usepackage{graphicx}

\newcommand{\be}{\begin{equation}}
\newcommand{\ee}{\end{equation}}
\newcommand{\ba}{\begin{eqnarray}}
\newcommand{\ea}{\end{eqnarray}}
\newcommand{\ban}{\begin{eqnarray*}}
\newcommand{\ean}{\end{eqnarray*}}

\begin{document}

\title{Curvature-Induced Mode Splitting and Phase Coexistence of a Multi-Site Lattice Gas on Hyperbolic 3-12 Lattices}
\author{Julian Juhi-Lian Ting} \email{tingjulian@gmail.com} 

\affiliation{De-Font Institute for Advanced Studies, Taichung 40344, Taiwan, R.O.C.}


\begin{abstract}
We investigate a lattice gas model with two- and three-site interactions on a hyperbolic 3-12 lattice, represented as a uniform $(3.12^2)$ tiling embedded in the Poincar\'e disk of constant negative Gaussian curvature $K = -1/R^2$. 
In contrast to the flat Euclidean 3-12 lattice, the hyperbolic metric modifies the geodesic edge lengths and polygon interior angles, which directly renormalizes the effective triangular coupling parameter while preserving local vertex symmetry under a discrete Fuchsian isometry group. 
By applying a star-triangle (decoration-decimation) transformation parameterized by a curvature-attenuated coupling ansatz, we establish an exact local algebraic mapping, for any prescribed effective coupling, from the grand partition function onto an equivalent eight-vertex representation on an underlying hyperbolic honeycomb lattice. 
Under the zero-external-field condition, we determine the closed-form polynomial equation governing the local bulk coexistence locus. 
Employing a local planar-analogue approximation that separates bulk thermodynamics from non-amenable boundary contributions, we obtain an analytical expression for the coexistence-curve diameter and propose a phenomenological spectral decomposition in terms of the discrete eigenmodes of the Fuchsian Laplacian.
\end{abstract}

\maketitle

\section{Introduction}

In their milestone 1952 formulation, Lee and Yang proved that the thermodynamic singularities governing liquid-gas coexistence can be mapped onto the distribution of complex zeros of the grand partition function in the complex fugacity plane~\citep{Lee1952}. 
While the Lee-Yang Circle Theorem guarantees that these zeros lie on the unit circle for isotropic two-body potentials, real fluid systems exhibit multi-body interactions that distort this circular locus. 
To characterize the experimental anomaly observed in the coexistence-curve diameter, $\rho_d = (\rho_{\mathrm{liq}} + \rho_{\mathrm{gas}})/2 \propto (T_c - T)^{1-\alpha}$, exact studies on planar kagom\'e lattices with pair and triplet interactions established that three-site couplings induce coexistence-curve diameter asymmetries and energy-like singularities via Ising mappings~\citep{Wu1989}. 
Subsequently, an analytical model of a lattice gas on the Euclidean 3-12 lattice with separable two-site ($J, J'$) and three-site ($J_3$) interactions was formulated~\citep{Ting1991,Ting1991a}, demonstrating that the three-site triangular interaction $J_3$ breaks particle-hole symmetry and generates the specific-heat-like $(1-\alpha)$ anomaly, which takes the logarithmic form $(T_c - T)\ln|T_c - T|$ in two dimensions ($\alpha = 0$), along the coexistence-curve diameter.

In subsequent decades, exact studies of statistical models on the 3-12 lattice have largely remained confined to flat Euclidean geometry, such as the determination of critical frontiers for $\mathrm{O}(n)$ loop configurations under flat spatial isotropy~\citep{Ding2012}. 
Recently, statistical physics has increasingly explored spin and lattice-gas systems on negatively curved manifolds, employing numerical techniques such as corner transfer matrix renormalization group (CTMRG) and vertex tensor-network simulations on hyperbolic tessellations~\citep{Serina2016,Mosko2025,Mou2026}. 
These numerical studies have highlighted that because hyperbolic graphs are non-amenable, boundary-dominated anomalies must be carefully separated from bulk behavior via bulk excess free-energy constructions~\citep{Serina2016}. 
Meanwhile, advances in hyperbolic crystallography and automorphic Bloch theory have provided a principled framework for defining compactified unit cells and spectral decompositions on quotient manifolds $\mathbb{H}^2/\Gamma$~\citep{Maciejko2021,Maciejko2022}, revealing curvature-induced spectral discretization and flat-band localization phenomena that complement localization and dressing-quantization effects observed in engineered photonic quasicrystals and atomic-like lattice ensembles~\citep{Zhang2024b,Zhang2020b}. 
In soft condensed matter, lipid bilayers and surfactant assemblies frequently form bicontinuous cubic phases, such as gyroid or Schwarz minimal surfaces, characterized by negative Gaussian curvature, where spatial curvature regulates phase separation and domain faceting~\citep{Paillusson2016,Wang2024a}, alongside synthetic realizations in hyperbolic coplanar waveguide resonator networks and photonic lattices. 
Moreover, embedding spin models on hyperbolic surfaces introduces geometric frustration that can enhance short-range order above the critical temperature~\citep{Sakaniwa2009} and induce glass-like behavior without quenched disorder~\citep{Baek2009}. 
While numerical studies confirm that curvature alters phase transition profiles, analytical baselines on curved multi-site lattices remain scarce.

In this work, we extend the multi-site 3-12 lattice gas model from the Euclidean plane to a hyperbolic manifold of constant negative Gaussian curvature $K = -1/R^2$. 
In the Euclidean plane, the 3-12 (truncated hexagonal) lattice is a uniform tiling with vertex configuration $(3.12^2)$, meaning one triangle and two dodecagons meet at every vertex. 
When embedded in the hyperbolic plane $\mathbb{H}^2$, the interior angles of triangles and dodecagons shrink according to the Gauss--Bonnet theorem, which rigidly ties the polygon angles and geodesic edge length $a_0$ to the curvature radius $R$ unless the tiling is continuously deformed, allowing the same $(3.12^2)$ topological connectivity to tile the curved space uniformly under a discrete Fuchsian isometry group~\citep{Baxter1982,Iwaniec2002}. 
By generalizing the star-triangle (decoration-decimation) transformation to this hyperbolic $(3.12^2)$ lattice, we establish an exact local algebraic mapping, for any given curvature-attenuated triangular coupling $\tilde{J}'$, from the multi-site lattice gas onto an equivalent eight-vertex representation on a hyperbolic honeycomb lattice. 
This local algebraic mapping enables us to determine the closed-form polynomial equation governing the zero-field bulk coexistence locus and to analyze, within a local planar-analogue approximation, how constant negative curvature and Fuchsian spectral modes modulate the coexistence-curve diameter.

\section{The Hyperbolic 3-12 Lattice Gas and Poincar{\'e} Disk Metric}

To formulate the lattice gas model on a negatively curved manifold, we embed the hyperbolic 3-12 lattice into the Poincar{\'e} disk model~\citep{Beardon1995}. 
In the Euclidean plane, a regular tessellation of identical $p$-gons with $q$ faces meeting at each vertex is denoted by the Schl{\"a}fli symbol $\{p, q\}$~\citep{Coxeter1947}. 
However, the 3-12 (truncated hexagonal) lattice is a semi-regular uniform tiling composed of two distinct polygonal faces, triangles and dodecagons, and is therefore characterized by the vertex configuration $(3.12^2)$, indicating that one triangle and two dodecagons meet at every vertex. 
When embedded in the hyperbolic plane $\mathbb{H}^2$ of constant negative Gaussian curvature $K = -1/R^2$, the interior angles $\theta_3$ of the equilateral triangles and $\theta_{12}$ of the regular dodecagons decrease below their Euclidean values $(\pi/3, 5\pi/6)$ in accordance with the Gauss--Bonnet theorem so that their sum around each vertex remains $\theta_3 + 2\theta_{12} = 2\pi$. 
Specifically, the hyperbolic areas $A_{\triangle}$ and $A_{12}$ of each elementary triangle and dodecagon are governed by their angular deficits via
\begin{equation}
A_{\triangle} = R^2 (\pi - 3\theta_3) \;, \qquad A_{12} = R^2 (10\pi - 12\theta_{12}) \;,
\end{equation}
which uniquely fixes the geodesic edge length $a_0$ in terms of the curvature radius $R$ and the interior angles.
For the canonical hyperbolic $(3.12^2)$ tiling generated by reflections across a fundamental hyperbolic triangle with angles $(\pi/2, \pi/3, \pi/12)$---corresponding to the orientation-preserving $(2,3,12)$ triangle group~\citep{Maciejko2021,Maciejko2022}---the interior angles are rigid and the dimensionless curvature ratio $\chi_\kappa = a_0/R$ assumes a fixed geometric value. 
To treat $\chi_\kappa$ as a continuously tunable parameter and examine the flat-space limit $K \to 0$ ($R \to \infty$), we consider a one-parameter family of deformed uniform $(3.12^2)$ tilings at fixed geodesic lattice spacing $a_0$, in which $(\theta_3, \theta_{12})$ vary continuously with $K$ subject to $\theta_3 + 2\theta_{12} = 2\pi$ and smoothly recover $(\pi/3, 5\pi/6)$ as $K \to 0$.
Within the hyperbolic symmetry group, a torsion-free Fuchsian translation subgroup $\Gamma \subset \mathrm{PSL}(2,\mathbb{R})$ acts as the group of conformal hyperbolic translations, defining a compactified genus-$g$ unit cell $\mathbb{H}^2/\Gamma$ analogous to a Bravais unit cell in Euclidean crystals.

In the Poincar{\'e} disk representation $\mathbb{D} = \{\zeta \in \mathbb{C} : |\zeta| < 1\}$, the Riemannian line element is given by
\begin{equation}
ds^2 = \frac{4 R^2 |d\zeta|^2}{(1 - |\zeta|^2)^2} \;,
\end{equation}
where $R = (-K)^{-1/2}$ is the radius of curvature. 
Although the Euclidean coordinate spacing appears compressed near the boundary $|\zeta| \to 1$, every triangle and every dodecagon in the $(3.12^2)$ tiling possesses identical geodesic edge lengths $a_0$ and identical hyperbolic areas across the entire manifold. 
Consequently, the system preserves discrete translational homogeneity along the hyperbolic geodesics, and the chemical potential (or fugacity $z = e^{\beta\mu}$) remains uniform across all lattice sites.

Following the Euclidean formulation~\citep{Ting1991,Ting1991a}, we assign reduced interaction energies $J$, $J'$, and $J_3$ (in units of $k_B T$) to the lattice bonds and faces: $J'$ denotes the nearest-neighbor two-site coupling along the edges of each elementary triangle, $J$ denotes the two-site coupling along the bridging bonds connecting adjacent triangles, and $J_3$ represents the three-site interaction among the three vertices of each elementary triangle $\triangle$. 
The grand partition function $\Xi_{\mathrm{hyp}}$ of the hyperbolic lattice gas is then written as
\begin{equation}
\Xi_{\mathrm{hyp}}(z, J, J', J_3) = \sum_{\{n_i=0,1\}} \left( \prod_{i} z^{n_i} \right) \left( \prod_{\langle ij \rangle} e^{J n_i n_j} \right) \left( \prod_{\langle ij \rangle '} e^{J' n_i n_j} \right) \left( \prod_{\triangle} e^{J_3 n_i n_j n_k} \right) \;,
\end{equation}
where $n_i \in \{0, 1\}$ is the occupation number at site $i$, $\langle ij \rangle$ runs over all inter-triangle bridging bonds, $\langle ij \rangle'$ runs over all intra-triangle edges, and $\triangle$ runs over all triangular faces of the $(3.12^2)$ lattice. 

Because hyperbolic tessellations are non-amenable graphs in which the number of boundary sites scales proportionally with the total volume, defining bulk phase coexistence requires isolating bulk thermodynamics from boundary-dominated states~\citep{Serina2016,Mosko2025}. 
In this work, the bulk thermodynamic limit is defined via the bulk excess free energy per site,
obtained by subtracting boundary-layer contributions on finite Poincar{\'e}-disk clusters,
or equivalently on a sequence of boundaryless compactified genus-$g$ quotients $\mathbb{H}^2/\Gamma_g$ with $g \to \infty$, 
whose total area $\mathrm{Area}(\mathbb{H}^2/\Gamma_g) = 4\pi R^2(g - 1)$ scales linearly with $g - 1$ by the Gauss--Bonnet theorem. 
In this curved geometry, the constant negative curvature $K = -1/R^2$ enters through two coupled mechanisms: first, the geodesic distance between interacting sites relative to $R$ renormalizes the effective dimensionless couplings $(J, J', J_3)$; second, the global connectivity of the twelve-sided loops resides on a non-Euclidean manifold governed by $\Gamma$. 
In the next section, we apply a star-triangle (decoration-decimation) transformation to reduce the triangular clusters and map Eq.~(3) onto an equivalent eight-vertex representation on a hyperbolic honeycomb lattice.

\begin{figure}[htbp]
\centering
\begin{tikzpicture}[scale=1.3, every node/.style={transform shape}]
  
  \begin{scope}[shift={(0,0)}]
    \fill[blue!10] (0,0.8) to[bend left=10] (-0.69,-0.4) 
                           to[bend left=10] (0.69,-0.4) 
                           to[bend left=10] (0,0.8) -- cycle;
    
    \node[circle, fill=black, inner sep=2pt, label=above right:{\small $n_1$}] (n1) at (0,0.8) {};
    \node[circle, fill=black, inner sep=2pt, label=below left:{\small $n_2$}] (n2) at (-0.69,-0.4) {};
    \node[circle, fill=black, inner sep=2pt, label=below right:{\small $n_3$}] (n3) at (0.69,-0.4) {};
    
    \node[circle, draw=black, fill=white, inner sep=1.8pt, label=above:{\small $\sigma_1$}] (s1) at (0,1.5) {};
    \node[circle, draw=black, fill=white, inner sep=1.8pt, label=below left:{\small $\sigma_2$}] (s2) at (-1.3,-0.75) {};
    \node[circle, draw=black, fill=white, inner sep=1.8pt, label=below right:{\small $\sigma_3$}] (s3) at (1.3,-0.75) {};

    \draw[thick, double] (n1) to[bend left=10] node[midway, left=2pt] {$\tilde{J}'$} (n2);
    \draw[thick, double] (n2) to[bend left=10] node[midway, below=2pt] {$\tilde{J}'$} (n3);
    \draw[thick, double] (n3) to[bend left=10] node[midway, right=2pt] {$\tilde{J}'$} (n1);
    
    \draw[thick, red] (n1) -- (s1) node[midway, right] {$J$};
    \draw[thick, red] (n2) -- (s2) node[midway, above left] {$J$};
    \draw[thick, red] (n3) -- (s3) node[midway, above right] {$J$};
    
    \node[blue] at (0,0.02) {$J_3$};
    
    \node at (0,-1.45) {\small (a) Hyperbolic $(3.12^2)$ Unit};
  \end{scope}

  \draw[-{Stealth[scale=1.3]}, line width=2pt, black!65] (1.8,0.2) -- (3.2,0.2) 
    node[midway, above=3pt, black, scale=0.85] {\textbf{Decimation}}
    node[midway, below=3pt, black, scale=0.8] {$\sum_{\{n_1,n_2,n_3\}}$};

  \begin{scope}[shift={(5,0)}]
    \coordinate (V) at (0,0.2);

    \node[circle, draw=black, fill=white, inner sep=1.8pt, label=above:{\small $\sigma_1$}] (bs1) at (0,1.5) {};
    \node[circle, draw=black, fill=white, inner sep=1.8pt, label=below left:{\small $\sigma_2$}] (bs2) at (-1.3,-0.75) {};
    \node[circle, draw=black, fill=white, inner sep=1.8pt, label=below right:{\small $\sigma_3$}] (bs3) at (1.3,-0.75) {};
    
    \draw[thick, red] (V) -- (bs1) node[midway, right] {$J$};
    \draw[thick, red] (V) -- (bs2) node[midway, above left] {$J$};
    \draw[thick, red] (V) -- (bs3) node[midway, above right] {$J$};
    
    \node[circle, draw=black, fill=red!20, inner sep=4.5pt] (node8v) at (V) {};
    \node[right=6pt of node8v, yshift=4pt, scale=0.9] {$\omega_{\mathrm{hyp}}(\sigma_1, \sigma_2, \sigma_3)$};
    \node[right=6pt of node8v, yshift=-6pt, scale=0.85, black!75] {$(a_{\mathrm{hyp}}, b_{\mathrm{hyp}}, c_{\mathrm{hyp}}, d_{\mathrm{hyp}})$};
    
    \node at (0,-1.45) {\small (b) Honeycomb Effective Node};
  \end{scope}

\end{tikzpicture}
\caption{Schematic representation of the exact local star-triangle decimation mapping on the hyperbolic $(3.12^2)$ lattice: (a) An elementary hyperbolic triangular cluster~\citep{Ting1991a} with geodesic edges carrying the curvature-renormalized intra-triangle coupling $\tilde{J}' = J'/\cosh(\chi_\kappa)$, a three-site interaction $J_3$ on the shaded face, and inter-triangle bridging bonds $J$ connected to neighboring states $(\sigma_1, \sigma_2, \sigma_3)$. (b) The resulting effective vertex on a hyperbolic honeycomb lattice~\citep{Ting1991}, obtained by summing over the internal occupation states $\{n_1, n_2, n_3\}$ to yield the vertex weights $\omega_{\mathrm{hyp}}(\sigma_1, \sigma_2, \sigma_3) \in \{a_{\mathrm{hyp}}, b_{\mathrm{hyp}}, c_{\mathrm{hyp}}, d_{\mathrm{hyp}}\}$.}
\label{fig:lattice_transformation}
\end{figure}
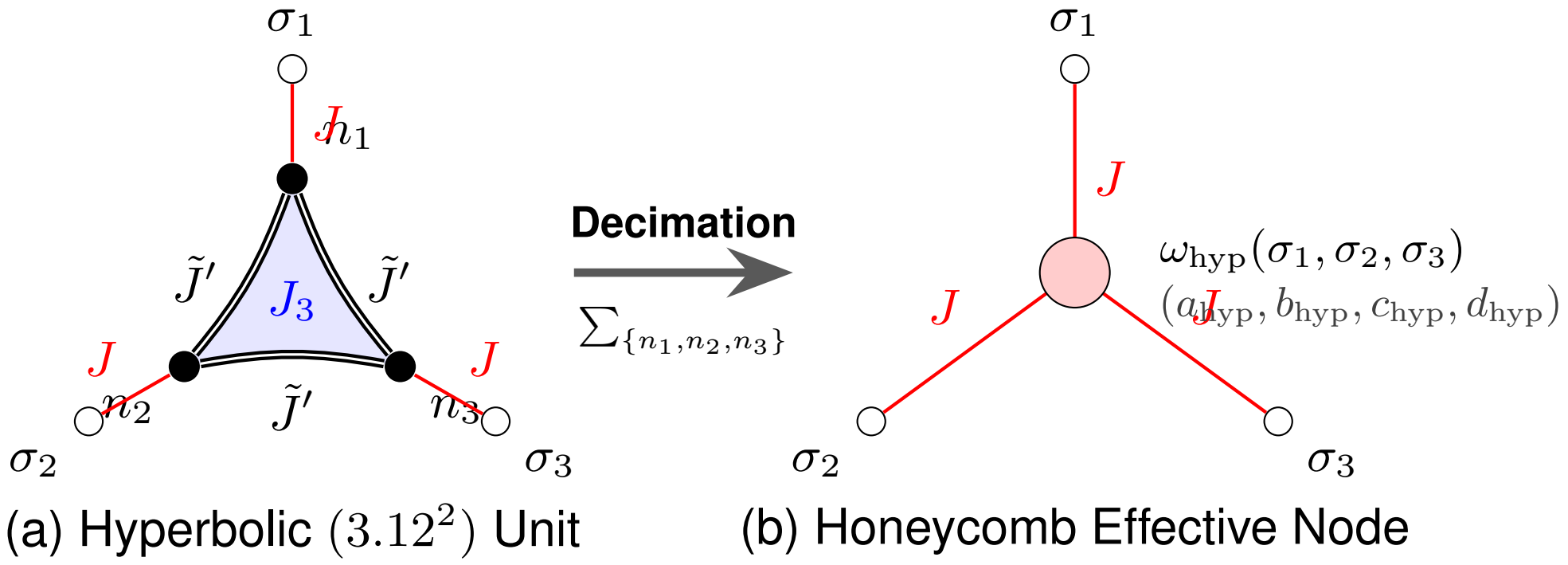

\section{Decoration-Decimation Transformation and Eight-Vertex Mapping}

\subsection{Hyperbolic Decoration Transformation and Effective Couplings}

To map the lattice gas on the hyperbolic $(3.12^2)$ lattice into a tractable equivalent vertex system, we perform a local decoration-decimation transformation~\citep{Ting1991,Ting1991a}, schematically illustrated in Fig.~\ref{fig:lattice_transformation}. 
Under constant negative Gaussian curvature $K = -1/R^2$, the geodesic distance along the edges of each elementary triangle is governed by the Poincar{\'e} metric. 
Let $z_0 = z$ denote the uniform fugacity across the homogeneous hyperbolic lattice, and let $\chi_\kappa = a_0 / R$ be the dimensionless curvature parameter defined as the ratio of the geodesic triangle edge length $a_0$ to the curvature radius $R$. 
To model the curvature-induced attenuation of interactions along the stretched intra-triangle geodesics, we adopt the phenomenological geometric ansatz $\tilde{J}' = J' / \cosh(\chi_\kappa)$, which smoothly recovers the bare Euclidean coupling $J'$ in the flat limit $R \to \infty$ ($\chi_\kappa \to 0$). 

By placing a decorating site with an effective fugacity $y_{\mathrm{hyp}}$ onto each intra-triangle bond $\tilde{J}'$, the local Boltzmann weight satisfies the algebraic identity:
\begin{equation}
z_0^{n_1+n_2} e^{\tilde{J}' n_1 n_2} = F_{\mathrm{hyp}} \sum_{n=0,1} y_{\mathrm{hyp}}^n e^{R_{\mathrm{hyp}}n(n_1+n_2)} \;,
\label{4}
\end{equation}
where $n_1, n_2 \in \{0, 1\}$ are the occupation states of the original triangle vertices and $n \in \{0, 1\}$ is the occupation state of the decorating site. 
Evaluating Eq.~\eqref{4} for the three distinct vertex configurations $(n_1, n_2) = (0,0), (1,0), (1,1)$ yields the exact transformation parameters:
\begin{align}
e^{R_{\mathrm{hyp}}} &= z_0 \left( \frac{1 - z_0 \tilde{u}'_{\mathrm{hyp}}}{1 - z_0} \right) \;, \label{5} \\
y_{\mathrm{hyp}} &= \frac{(1 - z_0)^2}{z_0^2 (\tilde{u}'_{\mathrm{hyp}} - 1)} \;, \label{6} \\
F_{\mathrm{hyp}} &= \frac{z_0^2 (\tilde{u}'_{\mathrm{hyp}} - 1)}{1 - 2z_0 + z_0^2 \tilde{u}'_{\mathrm{hyp}}} \;, \label{7}
\end{align}
where we define the Boltzmann factors
\begin{equation}
u_{\mathrm{hyp}} = e^J, \quad \tilde{u}'_{\mathrm{hyp}} = e^{\tilde{J}'} = e^{J' / \cosh(\chi_\kappa)}, \quad v_{\mathrm{hyp}} = e^{J_3} \;.
\end{equation}
In the zero-curvature limit $K \to 0$, $\tilde{u}'_{\mathrm{hyp}}$ reduces directly to the Euclidean Boltzmann factor $u' = e^{J'}$, restoring the standard flat-space decoration relations~\citep{Ting1991}.

\begin{figure}[htbp]
\centering
\begin{minipage}[t]{0.48\textwidth}
\centering
\begin{tikzpicture}
\begin{axis}[
    width=\textwidth,
    height=6.2cm,
    xlabel={Dimensionless curvature $\chi_\kappa = a_0/R$},
    ylabel={Coexistence fugacity ratio $z_{0,\mathrm{hyp}}/z_{0,\mathrm{flat}}$},
    xmin=0, xmax=2.0,
    ymin=0.95, ymax=2.15,
    xtick={0,0.5,1.0,1.5,2.0},
    ytick={1.0,1.3,1.6,1.9},
    grid=major,
    grid style={dashed, gray!30},
    legend pos=north west,
    legend style={font=\scriptsize, draw=black!40, fill=white, fill opacity=0.9},
    title={\small (a) Coexistence Locus Sensitivity},
    tick label style={font=\footnotesize},
    label style={font=\small}
]
\addplot[domain=0:2.0, samples=100, thick, blue] 
    {exp(0.75*(1 - 2/(exp(x)+exp(-x))))};
\addlegendentry{$1/\cosh(\chi_\kappa)$}

\addplot[domain=0:2.0, samples=100, thick, red, dashed] 
    {exp(0.75*(1 - exp(-0.5*x^2)))};
\addlegendentry{$\exp(-\chi_\kappa^2/2)$}

\addplot[domain=0:2.0, samples=100, thick, teal, dotted, line width=1.1pt] 
    {exp(0.75*(1 - 1/(1 + 0.5*x^2)))};
\addlegendentry{$(1 + \chi_\kappa^2/2)^{-1}$}

\addplot[domain=0:2.0, samples=100, thick, orange!85!black, dashdotted] 
    {exp(0.75*(1 - exp(-x)))};
\addlegendentry{$\exp(-\chi_\kappa)$}

\end{axis}
\end{tikzpicture}
\end{minipage}
\hfill
\begin{minipage}[t]{0.48\textwidth}
\centering
\begin{tikzpicture}
\begin{axis}[
    width=\textwidth,
    height=6.2cm,
    xlabel={Dimensionless curvature $\chi_\kappa = a_0/R$},
    ylabel={Normalized singular amplitude $A_{1,\mathrm{hyp}}/A_{1,\mathrm{flat}}$},
    xmin=0, xmax=2.0,
    ymin=0.0, ymax=1.05,
    xtick={0,0.5,1.0,1.5,2.0},
    ytick={0.0,0.25,0.5,0.75,1.0},
    grid=major,
    grid style={dashed, gray!30},
    legend pos=south west,
    legend style={font=\scriptsize, draw=black!40, fill=white, fill opacity=0.9},
    title={\small (b) Diameter Anomaly Sensitivity},
    tick label style={font=\footnotesize},
    label style={font=\small}
]
\addplot[domain=0:2.0, samples=100, thick, blue] 
    {(exp(1.5*(2/(exp(x)+exp(-x)))) - 1)/(exp(1.5) - 1)};
\addlegendentry{$1/\cosh(\chi_\kappa)$}

\addplot[domain=0:2.0, samples=100, thick, red, dashed] 
    {(exp(1.5*exp(-0.5*x^2)) - 1)/(exp(1.5) - 1)};
\addlegendentry{$\exp(-\chi_\kappa^2/2)$}

\addplot[domain=0:2.0, samples=100, thick, teal, dotted, line width=1.1pt] 
    {(exp(1.5/(1 + 0.5*x^2)) - 1)/(exp(1.5) - 1)};
\addlegendentry{$(1 + \chi_\kappa^2/2)^{-1}$}

\addplot[domain=0:2.0, samples=100, thick, orange!85!black, dashdotted] 
    {(exp(1.5*exp(-x)) - 1)/(exp(1.5) - 1)};
\addlegendentry{$\exp(-\chi_\kappa)$}

\end{axis}
\end{tikzpicture}
\end{minipage}
\caption{Sensitivity of the bulk phase coexistence properties to alternative curvature-attenuation forms $\tilde{J}' = J' f(\chi_\kappa)$ at representative intra-triangle coupling $J' = 1.5$: (a) Ratio of the hyperbolic coexistence fugacity to its flat-space value, $z_{0,\mathrm{hyp}}(\chi_\kappa)/z_{0,\mathrm{flat}}$, evaluated along the symmetric reference manifold; (b) Normalized singular amplitude factor $A_{1,\mathrm{hyp}}(\chi_\kappa)/A_{1,\mathrm{flat}} = (\tilde{u}'_{\mathrm{hyp}} - 1)/(u' - 1)$ governing the coexistence-curve diameter anomaly. All attenuation forms matching the second-order metric expansion $f(\chi_\kappa) = 1 - \chi_\kappa^2/2 + \mathcal{O}(\chi_\kappa^4)$, namely $1/\cosh(\chi_\kappa)$, $\exp(-\chi_\kappa^2/2)$, and $(1 + \chi_\kappa^2/2)^{-1}$, remain quantitatively consistent across the weak-to-moderate curvature regime ($\chi_\kappa \lesssim 1$), whereas first-order exponential decay $\exp(-\chi_\kappa)$ produces a steeper initial deviation.}
\label{fig:attenuation_sensitivity}
\end{figure}
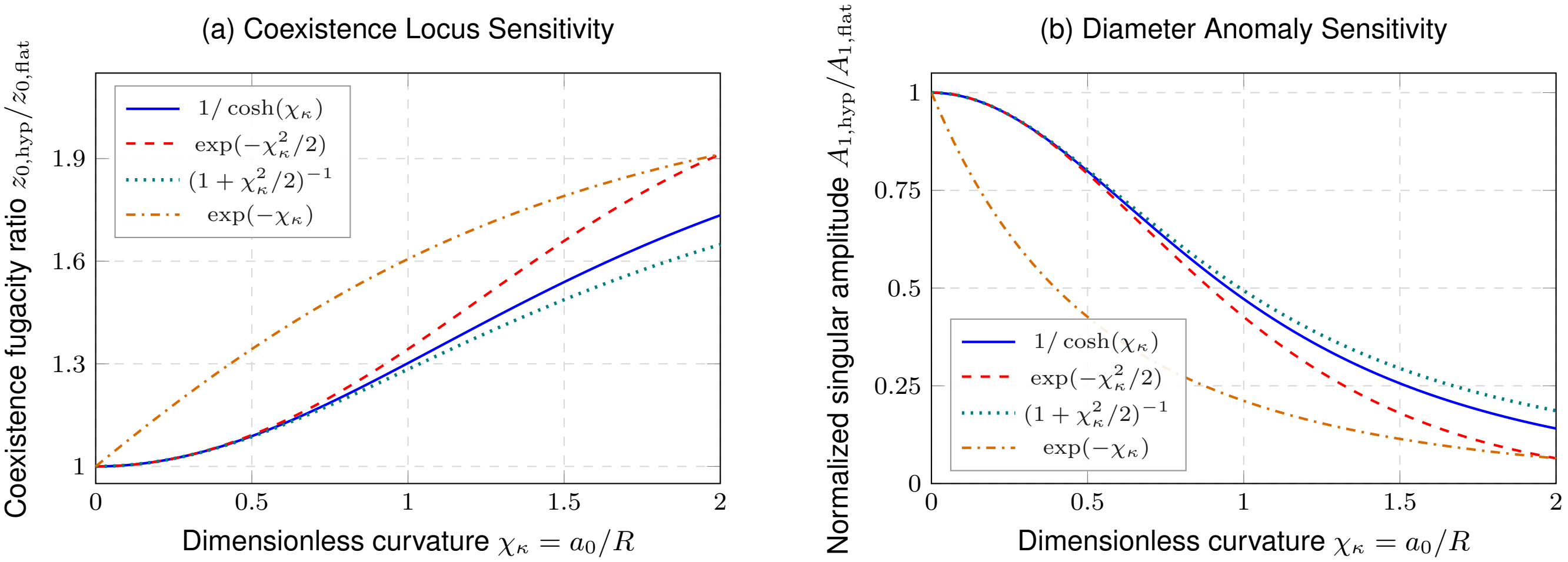

It is important to delineate which results of our formulation are algebraically exact and which depend on the specific coupling-attenuation ansatz. 
For any given effective Boltzmann factor $\tilde{u}'_{\mathrm{hyp}}$, the decoration parameters in Eqs.~\eqref{5}--\eqref{7}, the decimated honeycomb vertex weights derived below, and the closed-form polynomial governing the local zero-field coexistence locus are strictly exact at the local cluster level. 
Conversely, mapping these algebraic relations onto explicit functions of the geometric curvature parameter $\chi_\kappa = a_0/R$ relies on the phenomenological form $\tilde{J}' = J' f(\chi_\kappa)$. 
To assess the sensitivity of our thermodynamic predictions to this modeling choice, Fig.~\ref{fig:attenuation_sensitivity} compares four candidate attenuation functions satisfying $f(0) = 1$: the hyperbolic secant baseline $f(\chi_\kappa) = 1/\cosh(\chi_\kappa)$, a Gaussian geodesic decay $\exp(-\chi_\kappa^2/2)$, a rational Pad{\'e} form $(1 + \chi_\kappa^2/2)^{-1}$, and a first-order exponential decay $\exp(-\chi_\kappa)$. 
Because the hyperbolic metric induces even-order geodesic corrections in $\chi_\kappa$, all three forms sharing the second-order expansion $f(\chi_\kappa) = 1 - \chi_\kappa^2/2 + \mathcal{O}(\chi_\kappa^4)$ yield nearly identical coexistence fugacities and diameter anomaly amplitudes across the weak-to-moderate curvature regime ($\chi_\kappa \lesssim 1$, differing by less than $2\%$), whereas first-order exponential decay overestimates the initial curvature suppression.

\subsection{Derivation of the Effective Honeycomb Vertex Weights}

After decorating all three intra-triangle edges, the original triangle vertices $\{n_1, n_2, n_3\}$ are coupled solely to the three newly introduced decorating sites and to the three external neighbor vertices $(\sigma_1, \sigma_2, \sigma_3) \in \{0,1\}^3$ via the bridging bonds $J$, as shown in Fig.~\ref{fig:lattice_transformation}. 
Specifically, for a single decorated triangular cluster surrounded by fixed external states $(\sigma_1, \sigma_2, \sigma_3)$, summing over the three decorating site occupations yields the local cluster Boltzmann factor (up to the overall multiplicative constant $F_{\mathrm{hyp}}^3$):
\begin{equation}
\mathcal{W}(n_1, n_2, n_3 \mid \sigma_1, \sigma_2, \sigma_3) = u_{\mathrm{hyp}}^{n_1\sigma_1 + n_2\sigma_2 + n_3\sigma_3} v_{\mathrm{hyp}}^{n_1 n_2 n_3} \prod_{(ab) \in \triangle} \left[ 1 + y_{\mathrm{hyp}} e^{R_{\mathrm{hyp}}(n_a + n_b)} \right] \;,
\label{eq:cluster_weight}
\end{equation}
where $(ab)$ runs over the three intra-triangle pairs $(12)$, $(23)$, and $(31)$. 
Summing Eq.~\eqref{eq:cluster_weight} over all eight internal microstates $(n_1, n_2, n_3) \in \{0,1\}^3$ maps the grand partition function onto an equivalent vertex model on the underlying hyperbolic honeycomb lattice. 

Grouping the eight internal configurations by the total internal occupation number $N = n_1 + n_2 + n_3 \in \{0, 1, 2, 3\}$ (with combinatorial degeneracies $1, 3, 3, 1$) and factoring out the common prefactor $(1 + y_{\mathrm{hyp}})^3$ (which is absorbed into the overall partition function normalization together with $y_{\mathrm{hyp}}^{1/2}$ per honeycomb bond~\citep{Ting1991}), we evaluate $\omega_{\mathrm{hyp}}(\sigma_1, \sigma_2, \sigma_3)$ for the four symmetry-distinct external configurations:
\begin{align}
a_{\mathrm{hyp}} &= \omega_{\mathrm{hyp}}(0,0,0) = 4 + 3u_{\mathrm{hyp}} + u_{\mathrm{hyp}}^3 v_{\mathrm{hyp}}, \label{weight1} \\
b_{\mathrm{hyp}} &= \omega_{\mathrm{hyp}}(1,0,0) = \sqrt{y_{\mathrm{hyp}}} \left[ 3 + u_{\mathrm{hyp}} + \left( 1 + 2u_{\mathrm{hyp}} + u_{\mathrm{hyp}}^3 v_{\mathrm{hyp}} \right) e^{R_{\mathrm{hyp}}} \right], \label{weight2} \\
c_{\mathrm{hyp}} &= \omega_{\mathrm{hyp}}(1,1,0) = y_{\mathrm{hyp}} \left[ 2 + 2\left( 1 + u_{\mathrm{hyp}} \right) e^{R_{\mathrm{hyp}}} + u_{\mathrm{hyp}} \left( 1 + u_{\mathrm{hyp}}^2 v_{\mathrm{hyp}} \right) e^{2R_{\mathrm{hyp}}} \right], \label{weight3}\\
d_{\mathrm{hyp}} &= \omega_{\mathrm{hyp}}(1,1,1) = y_{\mathrm{hyp}}^{3/2} \left[ 1 + 3e^{R_{\mathrm{hyp}}} + 3u_{\mathrm{hyp}} e^{2R_{\mathrm{hyp}}} + u_{\mathrm{hyp}}^3 v_{\mathrm{hyp}} e^{3R_{\mathrm{hyp}}} \right] \;. 
\label{weight4}
\end{align}
Here, the external bridging factor $u_{\mathrm{hyp}}^{n_1\sigma_1 + n_2\sigma_2 + n_3\sigma_3}$ equals $1$, $u_{\mathrm{hyp}}^{n_1}$, $u_{\mathrm{hyp}}^{n_1+n_2}$, and $u_{\mathrm{hyp}}^{n_1+n_2+n_3}$ for $(\sigma_1,\sigma_2,\sigma_3) = (0,0,0)$, $(1,0,0)$, $(1,1,0)$, and $(1,1,1)$, respectively. 
Through Eqs.~\eqref{weight1}--\eqref{weight4}, the curvature-attenuated coupling $\tilde{J}'$ is encapsulated within the renormalized parameters $e^{R_{\mathrm{hyp}}}$ and $y_{\mathrm{hyp}}$, establishing an exact local algebraic mapping onto an eight-vertex representation on the hyperbolic honeycomb topology.

\subsection{Equivalent Ising Representation and Zero-Field Coexistence Locus}

Following the local algebraic mapping developed for the Euclidean 3-12 lattice~\citep{Ting1991}, the vertex model on the hyperbolic honeycomb lattice with weights $(a_{\mathrm{hyp}}, b_{\mathrm{hyp}}, c_{\mathrm{hyp}}, d_{\mathrm{hyp}})$ can be mapped onto an equivalent spin-$1/2$ Ising model on the same coordination-three topology with an effective nearest-neighbor coupling $K_{\mathrm{hyp}}$ and an effective magnetic field $L_{\mathrm{hyp}}$. 
Specifically, equating the local Boltzmann weights of the honeycomb vertex configurations with the corresponding Ising spin configurations yields the algebraic relations governing the effective field $L_{\mathrm{hyp}}$~\citep{Ting1991}. 
The local two-phase coexistence boundary is determined by the zero-field locus $L_{\mathrm{hyp}} = 0$, which requires the algebraic condition
\begin{equation}
V_{\mathrm{hyp}} = (a_{\mathrm{hyp}} + c_{\mathrm{hyp}}) y_{0,\mathrm{hyp}} - (b_{\mathrm{hyp}} + d_{\mathrm{hyp}}) = 0 \;,
\label{13}
\end{equation}
where $y_{0,\mathrm{hyp}}$ is given by
\begin{equation}
y_{0,\mathrm{hyp}} = \frac{\delta_{\mathrm{hyp}} - A_{\mathrm{hyp}} - C_{\mathrm{hyp}}}{B_{\mathrm{hyp}}} \;,
\end{equation}
with
\begin{equation}
\delta_{\mathrm{hyp}} = \left[ (A_{\mathrm{hyp}} - C_{\mathrm{hyp}})^2 + B_{\mathrm{hyp}}^2 + 4A_{\mathrm{hyp}}C_{\mathrm{hyp}} \right]^{1/2} \;,
\end{equation}
and the auxiliary quantities are defined as $A_{\mathrm{hyp}} = c_{\mathrm{hyp}}^2 - b_{\mathrm{hyp}}d_{\mathrm{hyp}}$, $B_{\mathrm{hyp}} = a_{\mathrm{hyp}}d_{\mathrm{hyp}} - b_{\mathrm{hyp}}c_{\mathrm{hyp}}$, and $C_{\mathrm{hyp}} = a_{\mathrm{hyp}}c_{\mathrm{hyp}} - b_{\mathrm{hyp}}^2$.

Substituting the curvature-modulated vertex weights from Eqs.~\eqref{weight1}--\eqref{weight4} into Eq.~\eqref{13} and expanding in powers of $z_0$ and $e^{R_{\mathrm{hyp}}}$, the common polynomial factor $t = \tilde{u}'_{\mathrm{hyp}}z_0^2 - 2z_0 + 1$ separates out from the numerator. 
Eliminating this trivial factor yields the sixth-degree polynomial equation governing the local zero-field coexistence locus on the hyperbolic $(3.12^2)$ lattice:
\begin{equation}
\begin{aligned}
&u_{\mathrm{hyp}}^6 (\tilde{u}'_{\mathrm{hyp}})^3 v_{\mathrm{hyp}} (u_{\mathrm{hyp}}^3 v_{\mathrm{hyp}}^2 - 3u_{\mathrm{hyp}}v_{\mathrm{hyp}} + 2)z_0^6 \\
&+ 6u_{\mathrm{hyp}}^4 (\tilde{u}'_{\mathrm{hyp}})^2 (u_{\mathrm{hyp}}^3 v_{\mathrm{hyp}}^2 - u_{\mathrm{hyp}}^2 v_{\mathrm{hyp}}^2 - u_{\mathrm{hyp}}v_{\mathrm{hyp}} + 1)z_0^5 \\
&+ 3u_{\mathrm{hyp}}^3 \tilde{u}'_{\mathrm{hyp}} (u_{\mathrm{hyp}}^2 \tilde{u}'_{\mathrm{hyp}} v_{\mathrm{hyp}} - 2u_{\mathrm{hyp}}\tilde{u}'_{\mathrm{hyp}} v_{\mathrm{hyp}} + 4u_{\mathrm{hyp}}^2 v_{\mathrm{hyp}} - 8u_{\mathrm{hyp}}v_{\mathrm{hyp}} + \tilde{u}'_{\mathrm{hyp}} + 4)z_0^4 \\
&+ 4u_{\mathrm{hyp}}^3 (-3\tilde{u}'_{\mathrm{hyp}} v_{\mathrm{hyp}} - 2v_{\mathrm{hyp}} + 3\tilde{u}'_{\mathrm{hyp}} + 2)z_0^3 \\
&+ 3u_{\mathrm{hyp}} (-u_{\mathrm{hyp}}^2 \tilde{u}'_{\mathrm{hyp}} v_{\mathrm{hyp}} - 4u_{\mathrm{hyp}}^2 v_{\mathrm{hyp}} + 2u_{\mathrm{hyp}}\tilde{u}'_{\mathrm{hyp}} - \tilde{u}'_{\mathrm{hyp}} + 8u_{\mathrm{hyp}} - 4)z_0^2 \\
&+ 6(-u_{\mathrm{hyp}}^3 v_{\mathrm{hyp}} - u_{\mathrm{hyp}}^2 v_{\mathrm{hyp}} + u_{\mathrm{hyp}}^2 + u_{\mathrm{hyp}} - 1)z_0 - (u_{\mathrm{hyp}}^3 v_{\mathrm{hyp}} - 3u_{\mathrm{hyp}} + 2) = 0 \;.
\end{aligned}
\label{eq:coexistence}
\end{equation}
For any prescribed effective parameter $\tilde{u}'_{\mathrm{hyp}}$, Eq.~\eqref{eq:coexistence} constitutes an exact local algebraic condition for zero-field phase coexistence, with the phenomenological curvature-attenuation ansatz entering only when $\tilde{u}'_{\mathrm{hyp}}$ is parameterized explicitly in terms of $\chi_\kappa$.

\subsection{Formulation of the Coexistence-Curve Diameter}

Along the coexistence locus defined by Eq.~\eqref{eq:coexistence}, the coexistence-curve diameter $\rho_{d,\mathrm{hyp}}$, which characterizes particle-hole symmetry breaking between the coexisting liquid and gas branches, is defined in the grand canonical ensemble as
\begin{equation}
\rho_{d,\mathrm{hyp}} = \frac{1}{2}(\langle \rho_{\mathrm{liq}} \rangle + \langle \rho_{\mathrm{gas}} \rangle) = -\frac{z_0}{2 k_B T} \frac{\partial \omega_{\mathrm{bulk}}}{\partial z_0} \;,
\end{equation}
where $\omega_{\mathrm{bulk}} = \lim_{M \to \infty} (\Omega_{\mathrm{hyp}} - \Omega_{\mathrm{boundary}})/M$ denotes the bulk excess grand potential per site after subtracting boundary-layer contributions, or equivalently the grand potential per site evaluated along a sequence of compactified genus-$g$ quotients $\mathbb{H}^2/\Gamma_g$ as $g \to \infty$.

To obtain a tractable analytical baseline for the bulk coexistence-curve diameter, we adopt a local planar-analogue approximation in which $\omega_{\mathrm{bulk}}$ of the hyperbolic honeycomb vertex model is evaluated using the standard honeycomb Ising elliptic-integral form~\citep{Ting1991}. 
While exact Ising free energies on non-amenable hyperbolic graphs generally exhibit mean-field-like critical behavior due to exponential boundary branching~\citep{Serina2016,Mosko2025}, this local integrable approximation isolates the algebraic interplay between curvature-renormalized couplings and three-site asymmetry. 
Expressing $\omega_{\mathrm{bulk}}$ in terms of the effective honeycomb Ising coupling $K_{\mathrm{hyp}}$, defined along $L_{\mathrm{hyp}} = 0$ by
\begin{equation}
e^{4K_{\mathrm{hyp}}} = \frac{(a_{\mathrm{hyp}} + c_{\mathrm{hyp}})(b_{\mathrm{hyp}} + d_{\mathrm{hyp}})}{(a_{\mathrm{hyp}} - c_{\mathrm{hyp}})(b_{\mathrm{hyp}} - d_{\mathrm{hyp}})} \;,
\label{eq:Khyp_def}
\end{equation}
and differentiating with respect to $z_0$, the coexistence-curve diameter takes the closed form:
\begin{equation}
\rho_{d,\mathrm{hyp}} = \frac{1 - z_0}{1 - 2z_0 + z_0^2 \tilde{u}'_{\mathrm{hyp}}} + z_0 \left( \frac{\partial K_{\mathrm{hyp}}}{\partial z_0} \right) \left[ -\tanh K_{\mathrm{hyp}} + \frac{1}{3} \coth(2K_{\mathrm{hyp}}) \left( 1 + \frac{2}{\pi} (2\tanh^2 2K_{\mathrm{hyp}} - 1) \mathcal{K}(k_c) \right) \right] \;,
\label{17}
\end{equation}
where $\mathcal{K}(k_c)$ denotes the complete elliptic integral of the first kind with modulus $k_c = 2 \sinh(2K_{\mathrm{hyp}})/\cosh^2(2K_{\mathrm{hyp}})$. 
At the honeycomb Ising critical point $\sinh(2K_{c,\mathrm{hyp}}) = \sqrt{3}$, the modulus approaches unity ($k_c \to 1$) and $\mathcal{K}(k_c) \sim \ln(4/\sqrt{1 - k_c^2})$ diverges logarithmically as $-\ln|T_{c,\mathrm{hyp}} - T|$, directly governing the critical singularity of $\rho_{d,\mathrm{hyp}}$.

\subsection{Curvature-Induced Mode Splitting of the Coexistence-Curve Diameter}

The critical behavior of $\rho_{d,\mathrm{hyp}}$ as the system approaches the critical temperature $T_{c,\mathrm{hyp}}$ is governed by the derivative $\partial K_{\mathrm{hyp}}/\partial z_0$ evaluated along the coexistence boundary in Eq.~\eqref{eq:coexistence}. 
By performing implicit differentiation of the coexistence locus with respect to $z_0$, we obtain the closed-form expression:
\begin{equation}
\frac{\partial K_{\mathrm{hyp}}}{\partial z_0} = \frac{u_{\mathrm{hyp}}^2 (1 - \tilde{u}'_{\mathrm{hyp}}) \left[ u_{\mathrm{hyp}}^2 \tilde{u}'_{\mathrm{hyp}} (u_{\mathrm{hyp}} v_{\mathrm{hyp}} - 1) z_0^2 - (u_{\mathrm{hyp}} - 1) \right] \left( u_{\mathrm{hyp}}^4 v_{\mathrm{hyp}}^2 - 6u_{\mathrm{hyp}}^2 v_{\mathrm{hyp}} + 4u_{\mathrm{hyp}}v_{\mathrm{hyp}} + 4u_{\mathrm{hyp}} - 3 \right)}{\mathcal{P}_{\mathrm{hyp}}(u_{\mathrm{hyp}}, \tilde{u}'_{\mathrm{hyp}}, v_{\mathrm{hyp}}, z_0)} \;,
\label{18}
\end{equation}
where $\mathcal{P}_{\mathrm{hyp}}(u_{\mathrm{hyp}}, \tilde{u}'_{\mathrm{hyp}}, v_{\mathrm{hyp}}, z_0)$ is a non-vanishing polynomial along the critical manifold.

To explore how global manifold topology and negative curvature modulate spatial fluctuations near criticality, we formulate a phenomenological spectral decomposition on a sequence of boundaryless compactified Fuchsian fundamental domains $\mathbb{H}^2/\Gamma_g$ of genus $g \ge 2$, constructed from nested torsion-free normal subgroups $\Gamma_g \triangleleft \Gamma$ with periodic automorphic boundary conditions~\citep{Maciejko2021,Maciejko2022}. 
Let $\{|\psi_k\rangle\}$ denote the orthonormal eigenbasis of the Fuchsian Laplace-Beltrami operator $\Delta_{\Gamma_g}$, satisfying $\Delta_{\Gamma_g} |\psi_k\rangle = \lambda_k |\psi_k\rangle$ with discrete eigenvalues $\lambda_k \ge 0$~\citep{Iwaniec2002}. 
Because $\lambda_k$ carries the dimension of inverse area $[L^{-2}]$, we form the dimensionless spectral ratio $\tilde{\lambda}_k = \lambda_k / |K| = \lambda_k R^2$. 
In terms of the heat-kernel spectral projector on $\mathbb{H}^2/\Gamma_g$, we define the normalized modal projection weights operationally as
\begin{equation}
w_k(\tilde{\lambda}_k) = \frac{e^{-\tau \tilde{\lambda}_k}}{\sum_{m} e^{-\tau \tilde{\lambda}_m}} \;,
\label{eq:wk_def}
\end{equation}
where $\tau = (a_0/R)^2 = \chi_\kappa^2$ is the dimensionless lattice regularization scale ensuring $\sum_k w_k(\tilde{\lambda}_k) = 1$. 
Although individual eigenvalues $\lambda_k$ and weights $w_k(\tilde{\lambda}_k)$ at finite genus depend on the specific quotient subgroup $\Gamma_g$, the exponential heat-kernel damping for $\tau > 0$ suppresses high-lying modes, while along a tower of coverings with $g \to \infty$ the normalized empirical spectral density converges to the bulk spectral measure on $\mathbb{H}^2$ (supported on the continuous spectrum $\tilde{\lambda} \ge 1/4$ together with any discrete low-lying modes), ensuring stability of the bulk thermodynamic response. 
Conjecturing that the bulk response resolves across these discrete automorphic eigenmodes, we write the modal expansion
\begin{equation}
\frac{\partial K_{\mathrm{hyp}}}{\partial z_0} = \sum_{k} w_k(\tilde{\lambda}_k) \, \mathcal{M}_{\mathrm{hyp}}(u_{\mathrm{hyp}}, \tilde{u}'_{\mathrm{hyp}}, v_{\mathrm{hyp}}, z_0) \;,
\label{19}
\end{equation}
where $\mathcal{M}_{\mathrm{hyp}}$ denotes the rational amplitude from Eq.~\eqref{18}.

Substituting Eqs.~\eqref{18} and \eqref{19} into Eq.~\eqref{17} and expanding around the non-flat critical temperature $T_{c,\mathrm{hyp}}$ within the local planar-analogue approximation, the logarithmic divergence of the complete elliptic integral $\mathcal{K}(k_c) \propto -\ln |T_{c,\mathrm{hyp}} - T|$ in two dimensions ($\alpha = 0$) generates a logarithmic singular term $(T_{c,\mathrm{hyp}} - T)\ln |T_{c,\mathrm{hyp}} - T|$ that is distinct from the regular linear background. 
Consequently, the coexistence-curve diameter resolves into a discrete modal expansion:
\begin{equation}
\rho_{d,\mathrm{hyp}} \sim A_0(T_{c,\mathrm{hyp}} - T) + \sum_{k} A^{(k)}_1(\tilde{\lambda}_k) \, (T_{c,\mathrm{hyp}} - T) \ln |T_{c,\mathrm{hyp}} - T| \;,
\label{mainresult}
\end{equation}
where $A_0$ is the regular background slope and $A^{(k)}_1(\tilde{\lambda}_k) \propto w_k(\tilde{\lambda}_k)\mathcal{M}_{\mathrm{hyp}}$ denotes the mode-resolved singular amplitude governed by the discrete spectrum $\{\lambda_k\}$ of the Fuchsian Laplacian.

\subsection{Asymptotic Reduction to the Euclidean Limit and Symmetry Restoration}

To verify the consistency of our formulation, we examine the simultaneous limits of vanishing spatial curvature ($K \to 0$) and vanishing three-site interaction ($J_3 \to 0$, or $v_{\mathrm{hyp}} \to 1$).

As the radius of curvature tends to infinity ($R \to \infty$), the Gaussian curvature vanishes ($K = -1/R^2 \to 0$) and the dimensionless geodesic scale parameter approaches zero ($\chi_\kappa = a_0/R \to 0$), yielding
\begin{equation}
\lim_{K \to 0} \cosh(\chi_\kappa) = 1 \;.
\end{equation}
In this flat limit, the curvature-attenuated coupling $\tilde{u}'_{\mathrm{hyp}} = e^{J' / \cosh(\chi_\kappa)}$ reduces to the bare Euclidean Boltzmann factor $u' = e^{J'}$, and both the coexistence polynomial Eq.~\eqref{eq:coexistence} and the diameter formula Eq.~\eqref{17} recover their exact flat-space forms~\citep{Ting1991,Ting1991a}. 
Simultaneously, the discrete Fuchsian group $\Gamma$ contracts to the Euclidean lattice translation group, and the discrete spectrum $\{\lambda_k\}$ merges into the continuous Fourier momentum spectrum $q^2 = k_x^2 + k_y^2$ of the flat Laplacian $\nabla^2$, collapsing the modal sum in Eq.~\eqref{mainresult} into a single bulk amplitude $A_1 = \sum_k A_1^{(k)}$ via the normalization $\sum_k w_k = 1$, which restores the classical Euclidean diameter expansion $\rho_{d,\mathrm{flat}} \sim A_0(T_c - T) + A_1(T_c - T)\ln|T_c - T|$~\citep{Ting1991}.

Furthermore, when the three-site interaction is switched off ($J_3 = 0 \implies v_{\mathrm{hyp}} = 1$), the factors in the numerator of Eq.~\eqref{18} simplify algebraically to
\begin{equation}
u_{\mathrm{hyp}}^4 v_{\mathrm{hyp}}^2 - 6u_{\mathrm{hyp}}^2 v_{\mathrm{hyp}} + 4u_{\mathrm{hyp}}v_{\mathrm{hyp}} + 4u_{\mathrm{hyp}} - 3 \;\xrightarrow{v_{\mathrm{hyp}}=1}\; (u_{\mathrm{hyp}} - 1)^3(u_{\mathrm{hyp}} + 3) \;,
\end{equation}
while the quadratic factor in $z_0$ becomes $(u_{\mathrm{hyp}} - 1)(u_{\mathrm{hyp}}^2 u' z_0^2 - 1)$. 
At the particle-hole symmetric critical fugacity $z_0 = 1/(u_{\mathrm{hyp}} \sqrt{u'})$~\citep{Ting1991}, the numerator $\mathcal{M}_{\mathrm{hyp}}$ vanishes identically. 
As a result, the logarithmic singular term $(T_c - T)\ln |T_c - T|$ disappears, and the coexistence-curve diameter reduces to the classical linear law of symmetric lattice gases:
\begin{equation}
\rho_{d,\mathrm{flat}} \sim A_0(T_c - T) \;.
\end{equation}
This confirms that the specific-heat-like logarithmic diameter anomaly requires the presence of the three-site interaction $J_3$ to break particle-hole symmetry, while the negative Gaussian curvature modulates the coexistence locus and distributes the singular response across the discrete Fuchsian eigenmodes within our phenomenological spectral framework.

\subsection{Implications for Bicontinuous Cubic Membranes and Soft Matter Systems}
\label{biophysics}

To connect these analytical results to physical soft-matter systems, we consider lipid bilayers and surfactant self-assemblies that form bicontinuous cubic phases, such as the Schwarz diamond (D) and gyroid (G) minimal surfaces. 
These periodic minimal surfaces are characterized by negative Gaussian curvature with typical radii of curvature on the nanometer scale ($R \sim 5$ to $50$~nm)~\citep{Paillusson2016,Wang2024a}. 
In such curved membranes, multi-component lipid mixtures experience effective two- and three-body packing interactions mediated by hydrophobic mismatch and spontaneous curvature.

It is important to note that on closed or periodic minimal surfaces embedded in three-dimensional Euclidean space, phase behavior is governed not only by local Gaussian curvature $K$, but also by global surface topology. 
By the Gauss-Bonnet theorem, the integrated Gaussian curvature over a compact unit cell of a minimal surface is directly tied to its topological genus $g$ via $\int K \, dA = 2\pi(2 - 2g)$. 
While the infinite hyperbolic plane $\mathbb{H}^2$ studied here models the local constant-negative-curvature environment without boundary constraints, compactifying $\mathbb{H}^2$ onto a finite-genus fundamental domain $\mathbb{H}^2/\Gamma_g$ imposes discrete spectral boundary conditions on the Laplace-Beltrami operator $\Delta_{\Gamma_g}$. 
Consequently, the discrete eigenmode decomposition in Eq.~\eqref{mainresult} provides a simplified theoretical framework for how combined curvature and topological constraints modulate the coexistence-curve asymmetry and drive multi-scale domain faceting~\citep{Paillusson2016}.

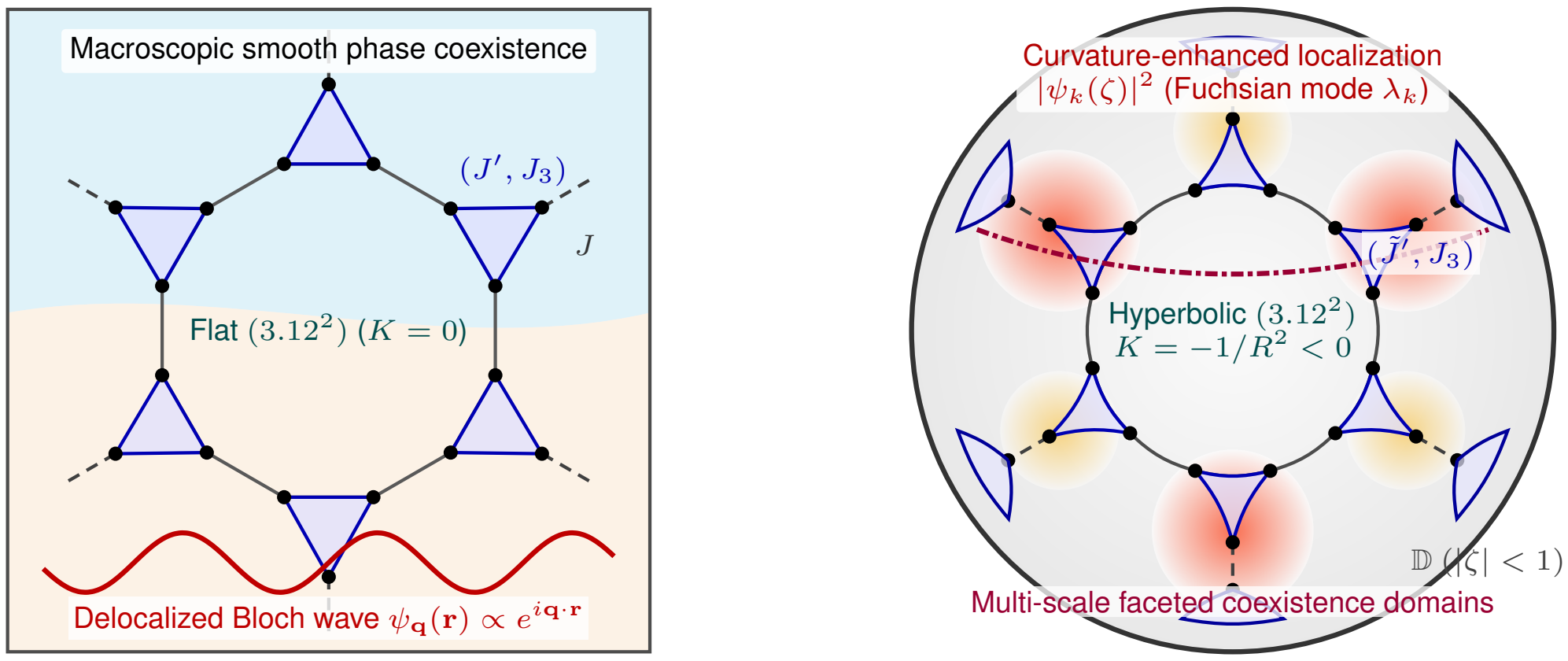
\begin{figure*}[t]
\centering
\begin{tikzpicture}[
    >=Stealth,
    font=\small,
    site/.style={circle, fill=black, inner sep=1.2pt},
    tri/.style={thick, draw=blue!70!black, fill=blue!12, fill opacity=0.75},
    bridge/.style={thick, draw=black!75, densely dashed}
]

\begin{scope}[shift={(0,0)}]
    \fill[gray!6] (-2.7,-2.7) rectangle (2.7,2.7);
    \fill[cyan!14, opacity=0.7] (-2.7,0.15) .. controls (-1.0,0.45) and (1.0,-0.25) .. (2.7,0.15) -- (2.7,2.7) -- (-2.7,2.7) -- cycle;
    \fill[orange!12, opacity=0.7] (-2.7,0.15) .. controls (-1.0,0.45) and (1.0,-0.25) .. (2.7,0.15) -- (2.7,-2.7) -- (-2.7,-2.7) -- cycle;
    \draw[thick, black!70] (-2.7,-2.7) rectangle (2.7,2.7);

    \def\Rflat{1.45}
    \foreach \i in {0,...,11} {
        \pgfmathsetmacro{\angA}{15 + 30*\i}
        \pgfmathsetmacro{\angB}{15 + 30*(\i+1)}
        \coordinate (V\i) at (\angA:\Rflat);
        \coordinate (Vnext\i) at (\angB:\Rflat);
    }
    \foreach \i in {0,...,11} {
        \draw[thick, black!65] (V\i) -- (Vnext\i);
    }

    \foreach \i in {0,2,4,6,8,10} {
        \pgfmathsetmacro{\angMid}{30 + 30*\i}
        \coordinate (Tip\i) at (\angMid:{\Rflat + 0.62});
        \draw[tri] (V\i) -- (Vnext\i) -- (Tip\i) -- cycle;
        \coordinate (Out\i) at (\angMid:{\Rflat + 1.12});
        \draw[bridge] (Tip\i) -- (Out\i);
        \node[site] at (Tip\i) {};
    }
    \foreach \i in {0,...,11} {
        \node[site] at (V\i) {};
    }

    \draw[very thick, red!75!black, domain=-2.4:2.4, samples=80, smooth]
        plot (\x, {-1.95 + 0.25*sin(220*\x)});
    \node[red!75!black, font=\scriptsize, fill=white, fill opacity=0.8, text opacity=1, inner sep=1pt]
        at (0, -2.42) {Delocalized Bloch wave $\psi_{\mathbf{q}}(\mathbf{r}) \propto e^{i\mathbf{q}\cdot\mathbf{r}}$};

    \node[font=\scriptsize, fill=white, fill opacity=0.85, text opacity=1, rounded corners=1pt, inner sep=2pt]
        at (0, 2.35) {Macroscopic smooth phase coexistence};
    \node[font=\scriptsize, teal!60!black] at (0, 0) {Flat $(3.12^2)$ ($K=0$)};
    \node[font=\scriptsize, blue!70!black] at (1.55, 1.35) {$(J', J_3)$};
    \node[font=\scriptsize, black!80] at (2.15, 0.72) {$J$};

    \node[anchor=north, font=\small\bfseries] at (0, -2.85) {(a) Euclidean Limit ($K = 0, \chi_\kappa = 0$)};
\end{scope}

\begin{scope}[shift={(7.6,0)}]
    \def\Rdisk{2.7}
    \shade[inner color=gray!4, outer color=gray!18] (0,0) circle (\Rdisk);
    \draw[very thick, black!80] (0,0) circle (\Rdisk);

    \shade[inner color=red!65!orange, outer color=red!0, opacity=0.65] (30:1.68) circle (0.68);
    \shade[inner color=red!65!orange, outer color=red!0, opacity=0.65] (150:1.68) circle (0.68);
    \shade[inner color=red!65!orange, outer color=red!0, opacity=0.65] (270:1.68) circle (0.68);
    \shade[inner color=orange!60!yellow, outer color=orange!0, opacity=0.45] (90:1.68) circle (0.50);
    \shade[inner color=orange!60!yellow, outer color=orange!0, opacity=0.45] (210:1.68) circle (0.50);
    \shade[inner color=orange!60!yellow, outer color=orange!0, opacity=0.45] (330:1.68) circle (0.50);

    \def\Rhyp{1.22}
    \foreach \i in {0,...,11} {
        \pgfmathsetmacro{\angA}{15 + 30*\i}
        \pgfmathsetmacro{\angB}{15 + 30*(\i+1)}
        \coordinate (H\i) at (\angA:\Rhyp);
        \coordinate (Hnext\i) at (\angB:\Rhyp);
        \draw[thick, black!70] (H\i) to[bend right=14] (Hnext\i);
    }

    \foreach \i in {0,2,4,6,8,10} {
        \pgfmathsetmacro{\angMid}{30 + 30*\i}
        \coordinate (HTip\i) at (\angMid:{\Rhyp + 0.56});
        \draw[tri] (H\i) to[bend right=14] (Hnext\i)
                         to[bend right=12] (HTip\i)
                         to[bend right=12] (H\i);
        \coordinate (HOut\i) at (\angMid:{\Rhyp + 0.96});
        \draw[bridge] (HTip\i) -- (HOut\i);
        \node[site] at (HTip\i) {};
        \node[site] at (HOut\i) {};

        \pgfmathsetmacro{\angL}{\angMid - 10}
        \pgfmathsetmacro{\angR}{\angMid + 10}
        \coordinate (B1) at (\angL:{\Rhyp + 1.24});
        \coordinate (B2) at (\angR:{\Rhyp + 1.24});
        \draw[thick, blue!60!black, fill=blue!10, fill opacity=0.7]
            (HOut\i) to[bend right=10] (B1) to[bend right=10] (B2) to[bend right=10] (HOut\i);
    }
    \foreach \i in {0,...,11} {
        \node[site] at (H\i) {};
    }

    \draw[very thick, purple!80!black, densely dashdotted]
        (-2.15, 0.85) .. controls (-0.8, 0.35) and (0.8, 0.35) .. (2.15, 0.85);

    \node[font=\scriptsize, teal!60!black, align=center] at (0, 0)
        {Hyperbolic $(3.12^2)$\\$K = -1/R^2 < 0$};
    \node[font=\scriptsize, red!70!black, fill=white, fill opacity=0.82, text opacity=1, rounded corners=1pt, inner sep=1.5pt, align=center]
        at (0, 2.15) {Curvature-enhanced localization\\$|\psi_k(\zeta)|^2$ (Fuchsian mode $\lambda_k$)};
    \node[font=\scriptsize, blue!70!black, fill=white, fill opacity=0.75, text opacity=1, inner sep=1pt]
        at (1.58, 0.65) {$(\tilde{J}', J_3)$};
    \node[font=\scriptsize, purple!80!black, fill=white, fill opacity=0.75, text opacity=1, inner sep=1pt]
        at (0, -2.28) {Multi-scale faceted coexistence domains};
    \node[font=\scriptsize, black!75] at (2.15, -1.95) {$\mathbb{D}\ (|\zeta|<1)$};

    \node[anchor=north, font=\small\bfseries] at (0, -2.85) {(b) Hyperbolic Manifold ($K < 0, \chi_\kappa > 0$)};
\end{scope}

\end{tikzpicture}
\caption{Schematic comparison of spatial mode localization and phase coexistence on $(3.12^2)$ lattices. (a) In the flat Euclidean limit ($K=0$), itinerant hopping $J$ and bare triangular couplings $(J', J_3)$ support extended Bloch waves $\psi_{\mathbf{q}}(\mathbf{r})$ and smooth macroscopic phase separation. (b) On the negatively curved Poincar\'e disk $\mathbb{D}$ ($K=-1/R^2 < 0$), geodesic stretching renormalizes the intra-triangle coupling to $\tilde{J}' = J'/\cosh(\chi_\kappa)$, where competition between bridging mobility $J$ and strong three-site interactions $J_3$ enhances spatial localization of discrete Fuchsian eigenmodes $|\psi_k(\zeta)|^2$ (red/orange hotspots) and drives multi-scale domain faceting (dash-dotted curve).}
\label{fig:localization_schematic}
\end{figure*}

In experimental realizations, curvature- and topology-modulated phase separation in bicontinuous cubic phases can be probed using high-resolution small-angle X-ray scattering (SAXS) or cryo-transmission electron microscopy (Cryo-TEM) to resolve spatially structured lipid domains. 
Beyond soft-matter membranes, synthetic hyperbolic $(3.12^2)$ lattices with tunable multi-site interactions can be engineered in superconducting coplanar waveguide resonator networks, coupled photonic waveguide arrays, and Rydberg atom optical tweezers, where microwave transmission spectroscopy, spatial fluorescence imaging, or site-resolved occupation readout can directly measure the discrete Fuchsian eigenmode splitting. 
In such correlated lattice platforms, the competition between particle mobility (itinerant hopping across bridging bonds) and geometric or flat-band localization driven by negative curvature governs the emergence of spatially modulated coexistence domains, as schematically illustrated in Fig.~\ref{fig:localization_schematic}. 
Furthermore, the geometric mode splitting derived here is physically distinct from conventional mechanisms of spectral discretization and anti-crossing, namely spatial confinement in finite quantum dots, hybridization between coupled two-level states or sublattices, and crystal-field or light-matter dressing quantization observed in engineered photonic quasicrystals and atomic-like ensembles~\citep{Zhang2024b,Zhang2020b}, 
as it originates intrinsically from the non-Euclidean metric and global Fuchsian topology of the manifold.

\section{Conclusion}

In this study, we have extended the lattice gas model with separable two-site ($J, J'$) and three-site ($J_3$) interactions from the flat Euclidean 3-12 lattice to a hyperbolic $(3.12^2)$ tiling embedded in the Poincar\'e disk of constant negative Gaussian curvature $K = -1/R^2$. 
By introducing a phenomenological curvature-attenuated coupling ansatz $\tilde{J}' = J'/\cosh(\chi_\kappa)$ to model geodesic stretching along the triangular edges while preserving discrete Fuchsian homogeneity, we generalized the star-triangle (decoration-decimation) transformation to the hyperbolic manifold. 
For any prescribed effective coupling $\tilde{J}'$, this exact local algebraic mapping reduces the multi-site lattice gas to an equivalent eight-vertex representation on a hyperbolic honeycomb lattice, where the curvature-renormalized interaction is absorbed into the effective transformation parameters $e^{R_{\mathrm{hyp}}}$ and $y_{\mathrm{hyp}}$.

Through the local equivalence with a spin-$1/2$ Ising system under zero external field, we derived the closed-form sixth-degree polynomial equation governing the bulk two-phase coexistence locus. 
Adopting a local planar-analogue approximation that separates bulk excess thermodynamics from non-amenable boundary contributions, we obtained an analytical baseline for the coexistence-curve diameter $\rho_{d,\mathrm{hyp}}$ featuring a logarithmic critical singularity $(T_{c,\mathrm{hyp}} - T)\ln |T_{c,\mathrm{hyp}} - T|$, and formulated a phenomenological spectral decomposition in terms of the discrete eigenmodes $\{\lambda_k\}$ of the Fuchsian Laplace-Beltrami operator $\Delta_{\Gamma_g}$ on a sequence of compactified fundamental domains $\mathbb{H}^2/\Gamma_g$. 
Along a continuous family of deformed $(3.12^2)$ tilings in the simultaneous limits of vanishing curvature ($K \to 0$) and vanishing three-site coupling ($J_3 \to 0$), the modal sum smoothly collapses and restores the classical linear diameter law of symmetric Euclidean lattice gases. 
While these results provide a tractable analytical benchmark for phase separation on curved manifolds, bicontinuous cubic membranes, and synthetic hyperbolic resonator or photonic arrays, future numerical investigations using hyperbolic CTMRG with boundary-layer subtraction~\citep{Serina2016} or vertex tensor networks on compactified genus-$g$ surfaces~\citep{Mosko2025} will be valuable to test the coexistence polynomial quantitatively and characterize deviations beyond the local planar-analogue approximation.

\section{Conflict of Interests Statement}
There is no conflict of interests.

\section{Data Availability Statement}
No datasets were generated or analyzed during the current study.

\section{Author Contributions}
The entirety of this research, including conceptual design, model development, theoretical derivations, and manuscript preparation, was conducted solely by the author (J. J.-L. T.).

\section{Author Declaration}
The author declares no competing financial or personal interests.

\section{Acknowledgement}
I would like to express my sincere gratitude to John Ogilvie for his invaluable assistance with my English manuscript preparation spanning 
from the commencement of my PhD candidacy until he disappeared with Covid-19. 
I also deeply thank my parents for providing me a shelter in Taiwan that enabled the sustained execution of these theoretical investigations.

\section{Funding available statement}

This research received no grant from any funding agency in the public, commercial, or not-for-profit sectors.


%

\newpage
\section*{Highlights}

\begin{itemize}
    \item Exact star-triangle mapping of multi-site lattice gas onto hyperbolic honeycomb net.
    \item Closed-form sixth-degree polynomial governs the zero-field bulk coexistence locus.
    \item Logarithmic coexistence-curve diameter anomaly persists under negative curvature.
    \item Curvature splits the critical diameter singularity across Fuchsian Laplacian modes.
    \item Smoothly recovers classical Euclidean linear diameter law as curvature vanishes.
\end{itemize}

\vskip 10cm

\begin{tikzpicture}[
    >=Stealth,
    panel/.style={
        draw=bordergray, 
        line width=1pt, 
        rounded corners=6pt, 
        fill=panelbg
    },
    titlebox/.style={
        fill=navy, 
        text=white, 
        font=\bfseries\small, 
        rounded corners=3pt, 
        inner xsep=8pt, 
        inner ysep=4pt
    },
    eqbox/.style={
        draw=navy!40, 
        fill=white, 
        rounded corners=4pt, 
        line width=0.8pt, 
        inner sep=5pt
    }
]

\useasboundingbox (-0.15, -0.1) rectangle (16.35, 6.35);

\node[font=\bfseries\normalsize, text=navy, anchor=center] at (8.1, 6.05) 
    {Curvature-Induced Mode Splitting \& Phase Coexistence on Hyperbolic $(3.12^2)$ Lattices};

\draw[panel] (0, 0) rectangle (5.0, 5.65);
\node[titlebox] at (2.5, 5.25) {1. Hyperbolic $(3.12^2)$ Decimation};

\begin{scope}[shift={(2.5, 3.52)}]
    \shade[inner color=white, outer color=teal!12] (0,0) circle (1.30);
    \draw[navy, line width=1.1pt] (0,0) circle (1.30);
    
    \foreach \ang in {0, 60, 120, 180, 240, 300} {
        \draw[teal!35, line width=0.6pt] (\ang:1.30) to[bend right=28] (\ang+60:1.30);
        \draw[teal!25, line width=0.5pt] (\ang+30:1.30) to[bend left=45] (\ang+150:1.30);
    }

    \fill[amber!20] (90:0.55) -- (210:0.55) -- (330:0.55) -- cycle;
    \draw[crimson, line width=1.3pt] (90:0.55) to[bend right=12] (210:0.55);
    \draw[crimson, line width=1.3pt] (210:0.55) to[bend right=12] (330:0.55);
    \draw[crimson, line width=1.3pt] (330:0.55) to[bend right=12] (90:0.55);

    \draw[navy, line width=1.2pt] (90:0.55) -- (90:1.05);
    \draw[navy, line width=1.2pt] (210:0.55) -- (210:1.05);
    \draw[navy, line width=1.2pt] (330:0.55) -- (330:1.05);

    \foreach \ang in {90, 210, 330} {
        \fill[navy] (\ang:0.55) circle (2.1pt);
        \fill[white, draw=navy, line width=1pt] (\ang:1.05) circle (1.9pt);
    }
    \node[font=\scriptsize\bfseries, text=crimson] at (0, -0.04) {$J_3$};
    \node[font=\scriptsize\bfseries, text=crimson] at (-0.54, 0.20) {$\tilde{J}'$};
    \node[font=\scriptsize\bfseries, text=navy] at (0.20, 0.84) {$J$};
\end{scope}

\node[font=\scriptsize\bfseries, text=navy] at (2.5, 1.92) {$\mathbb{D}: \; K = -1/R^2 < 0$};

\node[eqbox, font=\scriptsize, align=center, text width=4.4cm] at (2.5, 0.88) {
    $\tilde{J}' = \dfrac{J'}{\cosh(\chi_\kappa)}, \quad \chi_\kappa = \dfrac{a_0}{R}$\\[4pt]
    \textcolor{teal}{\textbf{Exact Mapping}} $\rightarrow$ \textbf{8-Vertex Honeycomb}
};

\draw[->, line width=2pt, amber] (5.05, 2.82) -- (5.55, 2.82);

\draw[panel] (5.6, 0) rectangle (10.8, 5.65);
\node[titlebox] at (8.2, 5.25) {2. Exact Locus \& Mode Splitting};

\node[eqbox, font=\scriptsize, align=center, text width=4.7cm] at (8.2, 4.22) {
    \textbf{Zero-Field Coexistence Polynomial ($L_{\text{hyp}}=0$):}\\[3pt]
    $\sum_{m=0}^{6} c_m\big(u_{\text{hyp}}, \tilde{u}'_{\text{hyp}}, v_{\text{hyp}}\big)\, z_0^m = 0$
};

\node[font=\scriptsize\bfseries, text=navy, align=center] at (8.2, 3.32) 
    {Fuchsian Spectrum ($\Delta_{\Gamma_g} |\psi_k\rangle = \lambda_k |\psi_k\rangle$)};

\begin{scope}[shift={(6.0, 1.65)}]
    \draw[slate, line width=1.6pt] (0.15, 0.8) -- (1.25, 0.8);
    \node[font=\scriptsize, text=slate, align=center] at (0.70, 0.32) {Flat ($K=0$)\\Single $A_1$};

    \draw[dashed, amber, line width=0.9pt] (1.25, 0.8) -- (2.15, 1.32);
    \draw[dashed, amber, line width=0.9pt] (1.25, 0.8) -- (2.15, 0.96);
    \draw[dashed, amber, line width=0.9pt] (1.25, 0.8) -- (2.15, 0.60);
    \draw[dashed, amber, line width=0.9pt] (1.25, 0.8) -- (2.15, 0.24);

    \draw[crimson, line width=1.6pt] (2.15, 1.32) -- (3.25, 1.32) node[right, font=\scriptsize] {$\tilde{\lambda}_0$ ($w_0$)};
    \draw[teal, line width=1.4pt] (2.15, 0.96) -- (3.25, 0.96) node[right, font=\scriptsize] {$\tilde{\lambda}_1$ ($w_1$)};
    \draw[navy, line width=1.2pt] (2.15, 0.60) -- (3.25, 0.60) node[right, font=\scriptsize] {$\tilde{\lambda}_2$ ($w_2$)};
    \draw[slate, line width=1pt] (2.15, 0.24) -- (3.25, 0.24) node[right, font=\scriptsize] {$\tilde{\lambda}_k \ge \frac{1}{4}$};
\end{scope}

\node[eqbox, font=\scriptsize, align=center, text width=4.7cm] at (8.2, 0.88) {
    $w_k(\tilde{\lambda}_k) = \dfrac{e^{-\tau \tilde{\lambda}_k}}{\sum_m e^{-\tau \tilde{\lambda}_m}}, \quad \tau = \chi_\kappa^2$
};

\draw[->, line width=2pt, amber] (10.85, 2.82) -- (11.35, 2.82);

\draw[panel] (11.4, 0) rectangle (16.2, 5.65);
\node[titlebox] at (13.8, 5.25) {3. Diameter Anomaly \& Domains};

\begin{scope}[shift={(12.05, 2.55)}]
    \draw[->, thick, slate] (0, 0) -- (3.55, 0) node[right, font=\scriptsize] {$\rho$};
    \draw[->, thick, slate] (0, 0) -- (0, 2.05) node[above, font=\scriptsize] {$T$};

    \draw[navy, line width=1.5pt] (0.35, 0.1) .. controls (0.5, 1.3) and (1.3, 1.75) .. (1.95, 1.75)
        .. controls (2.5, 1.75) and (3.0, 1.2) .. (3.25, 0.1);
    
    \fill[crimson] (1.95, 1.75) circle (2.5pt);
    \node[font=\scriptsize\bfseries, text=crimson, above] at (1.95, 1.75) {$T_{c,\text{hyp}}$};

    \draw[dashed, slate, line width=1pt] (1.95, 1.75) -- (1.95, 0.1);
    \node[font=\tiny, text=slate, rotate=90] at (2.14, 0.85) {$J_3=0$ (Linear)};

    \draw[crimson, line width=1.4pt] (1.95, 1.75) .. controls (1.75, 1.25) and (1.55, 0.65) .. (1.45, 0.1);
    \node[font=\scriptsize\bfseries, text=crimson, left] at (1.56, 0.82) {$\rho_{d,\text{hyp}}$};

    \node[font=\tiny\bfseries, text=teal] at (0.65, 0.35) {Gas};
    \node[font=\tiny\bfseries, text=amber] at (2.75, 0.35) {Liquid};
\end{scope}

\node[eqbox, font=\scriptsize, align=center, text width=4.4cm] at (13.8, 1.12) {
    $\rho_{d,\text{hyp}} \sim A_0\Delta T + \sum_k A_1^{(k)}(\tilde{\lambda}_k)\,\Delta T \ln|\Delta T|$\\[4pt]
    \textcolor{navy}{\textbf{Systems:}} Gyroid/Diamond Membranes\\[1pt]
    \& Hyperbolic Photonic Arrays
};

\end{tikzpicture}

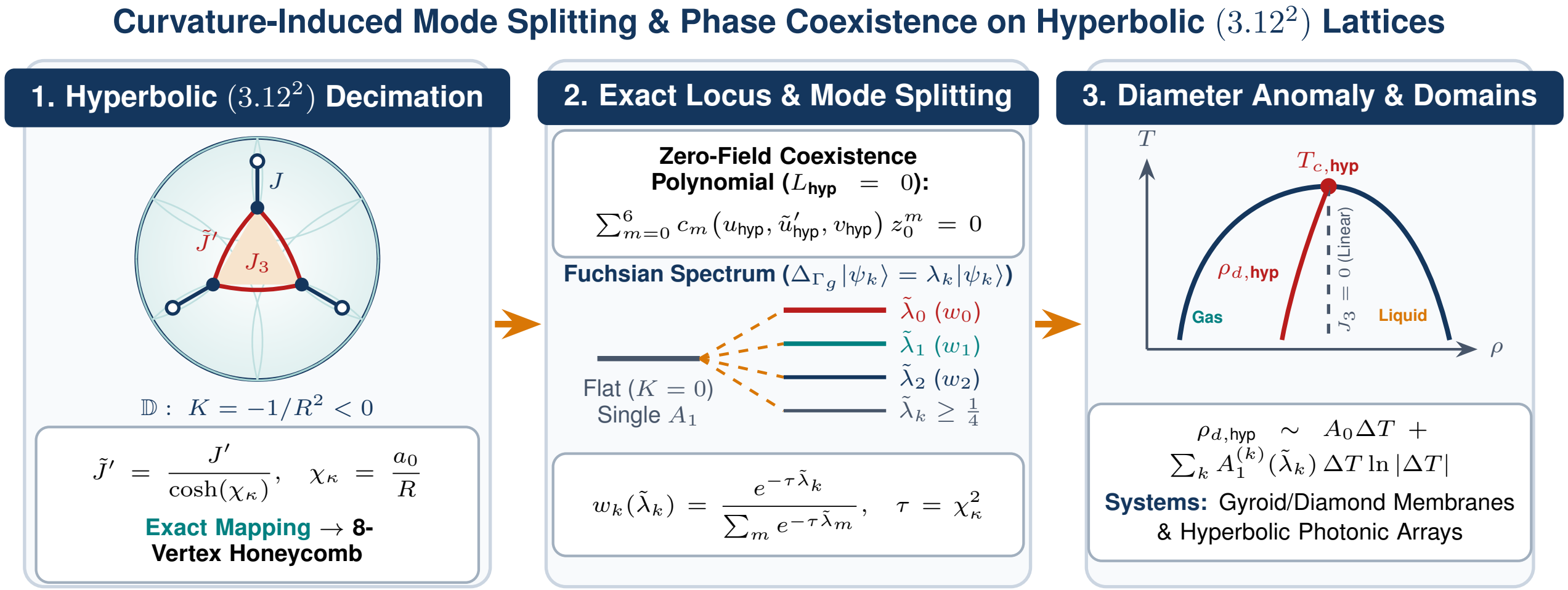
\end{document}